\documentclass[ProofPDF]{./Styles/Jnls-Template-V3}
\usepackage{tikz}
\usetikzlibrary{arrows.meta, matrix, fit, backgrounds}

\hypersetup{final,colorlinks,allcolors=BlueTextColor}

\begin{document}

\hypersetup{linkcolor=BlueTextColor}

\makeatletter
\renewcommand\publisherlogo{}   
\gdef\printartdetails{}         
\def\@rectoheadtop{Preprint. Under review at TISMIR.}  
\def\@versoheadtop{Preprint. Under review at TISMIR.}
\makeatother

\jname{Transactions of the International Society for Music Information Retrieval }
\jvol{00}
\jissue{00}
\jmonth{season}
\jyear{xxx}
\jid{doi}
\artid{xx.xxxx/xxxx.xx}
\filename{main}
\def\MSFirstPage{\pageref{startPage_Label}}
\def\MSLastPage{\pageref{endPage_Label}}
\graphicspath{{./figures/}}
\label{startPage_Label}
\title{SIMAP: A Large-Scale Sample-Based Instrument Dataset}

\articletype{PREPRINT}

\author[1]{Haokun Tian}
\howtociteauthor[1]{Haokun Tian}
\rhauthor[1]{H. Tian}
\author[2]{Stefan Lattner}
\howtociteauthor[2]{Stefan Lattner}
\rhauthor[2]{S. Lattner}
\author[3]{Charalampos Saitis}
\howtociteauthor[3]{Charalampos Saitis}
\rhauthor[3]{C. Saitis}

\aff[1]{Queen Mary University of London, UK, \href{mailto:haokun.tian@qmul.ac.uk}{haokun.tian@qmul.ac.uk}}
\aff[2]{Sony Computer Science Laboratories Paris, France, \href{mailto:stefan.lattner@sony.com}{stefan.lattner@sony.com}}
\aff[3]{Queen Mary University of London, UK, \href{mailto:c.saitis@qmul.ac.uk}{c.saitis@qmul.ac.uk}}
\afflnote{*Author affiliations can be found in the back matter of this article}

\begin{history}
\submitted{\submittedday{xxx}\submittedmonth{xxx}\submittedyear{xxx}}
\accepted{\acceptedday{xxx}\acceptedmonth{xxx}\acceptedyear{xxx}}
\published{\publishedday{xxx}\publishedmonth{xxx}\publishedyear{xxx}}
\end{history}

\begin{abstract}[ABSTRACT]
We introduce the SIMAP dataset, comprising 97,494 sample-based, MIDI-controlled instruments and labels, together with a Python synthesis interface for fast audio rendering. The instruments are sourced from the Musical Artifacts platform and processed through a series of filtering and deduplication steps. We provide train, validation, and test splits, along with three curated subsets covering General MIDI instruments, instruments with verified text labels, and world instruments, containing 4,212, 6,904, and 128 instruments, respectively. The synthesis interface supports SoundFont and SFZ formats and is efficient enough to render audio samples on-the-fly during model training.

To evaluate the audio distribution offered by SIMAP, we compare samples rendered from SIMAP with those from four well-known datasets: the RWC Instruments Database, NSynth, Synth1B1, and FSD50K. By evaluating the extent to which each dataset covers the others, we find that SIMAP ranks first in its coverage of NSynth, Synth1B1, and FSD50K, and second in its coverage of the RWC Instruments Database. We further demonstrate the use of SIMAP for training models that infer instrument identity from audio. Using the same training recipe and varying only the training dataset (SIMAP or NSynth), we evaluate the resulting models on unseen data from the RWC Instruments Database using a same-instrument retrieval task. The model trained on SIMAP achieves a mAP of 20.5\%, compared with 15.4\% for the model trained on NSynth, demonstrating the improved generalisation enabled by SIMAP.

By releasing this dataset, we hope to support not only audio machine learning but also the broader use of synthesised samples in research, such as listening studies in perceptual and cognitive experiments.
\end{abstract}

\begin{keyword}[KEYWORDS:]

Sample-based instrument, dataset, timbre, audio synthesis, MIDI

\end{keyword}

\maketitle


\section{Introduction}\label{sec:intro}

Datasets of musical sounds are essential for music information research, supporting a wide range of learning tasks. Datasets of acoustic instrument recordings, such as OrchideaSOL~\citep{cella2020orchideasol} and the RWC Instruments Database~\citep{goto2003rwc}, capture the realism and expressive characteristics of physical instruments. However, such datasets are costly to collect and difficult to scale. By contrast, fully synthetic datasets such as Synth1B1~\citep{turian2021one} contain vast amounts of audio generated by randomly sampling synthesiser parameters. Despite their diversity and scalability, such datasets often do not reflect the timbres found in real-world music. Fully acoustic and fully synthetic datasets thus present a trade-off: the former offer realism but scale poorly, whereas the latter scale easily but lack realism.

NSynth~\citep{engel2017neural} occupies a middle ground between these extremes. It provides 305,979 individual notes from 1,006 pitched instruments across 11 instrument families. Notably, these notes were rendered with sample-based instruments, which combine recorded source material with synthetic sound manipulation. This places sample-based instruments, as a category, between acoustic recordings and fully synthetic generation. Compared with acoustic recordings, they are more scalable: recorded samples are packaged with a playback engine that manipulates them during rendering, so a limited set of recordings can generate a wide range of new sounds. Compared with fully synthetic generation, they retain a stronger connection to recorded sound, potentially offering closer resemblance to common musical timbres.

Datasets rendered with sample-based instruments have supported a range of MIR tasks. NSynth's isolated notes have driven research in neural audio synthesis, from the original WaveNet-style autoencoder~\citep{engel2017neural} to GANSynth~\citep{engel2019gansynth}, DDSP~\citep{engel2020ddsp}, and GANStrument~\citep{narita2023ganstrument}. NSynth also serves as a benchmark for pitch and instrument classification in audio representation evaluations such as HEAR~\citep{turian2022hear}, HARES~\citep{wang2022towards}, and MARBLE~\citep{yuan2023marble}. 

Slakh2100~\citep{manilow2019cutting} extends sample-based rendering to multi-track music, rendering 2,100 songs from the Lakh MIDI dataset~\citep{raffel2016learning} into mixtures with aligned stems and MIDI. It has since supported source separation~\citep{manilow2019cutting}, multi-instrument transcription~\citep{gardner2021mt3, chang2024yourmt3+}, and stem retrieval from mixtures~\citep{braun2026retrieving}.

However, both NSynth and Slakh2100 release only the rendered audio. The underlying instruments, drawn from commercial sample libraries, are not freely available for reuse. Consequently, most users cannot play these instruments to render new notes. For example, although NSynth covers each instrument's pitch range at five velocity levels, every note is held for a fixed 3 seconds within a 4-second clip, so other note durations are unavailable. Similarly, Slakh's rendered audio is restricted to songs from the Lakh MIDI dataset. These datasets thus demonstrate the potential of sample-based sound generation, while leaving open the question of how to provide large-scale access to the instruments themselves. Such access would not only support scaling, but also let users decide how to scale, from isolated notes with chosen rendering parameters to full mixtures rendered from their own MIDI data.

In this work, we introduce \textbf{SIMAP} (Sample-based Instruments from the Musical Artifacts Platform), a large-scale dataset that makes the instruments themselves available for control and reuse. SIMAP contains 97,494 redistributable sample-based instruments with text labels, collected from 7,087 files uploaded by 1,253 users to musical-artifacts.com, a community-driven platform for sharing and preserving digital music resources. SIMAP makes these instruments available as reusable sound generators through a unified synthesis interface that supports both SoundFont (SF2/SF3) and SFZ formats. For uses that do not involve AI training, each instrument retains the license declared by its uploader (Table~\ref{tab:licence_distribution}). For AI training, SIMAP may be used for non-commercial research only, under an agreement with the Musical Artifacts platform. To support effective use of this large and diverse collection, we make the following contributions:
\begin{itemize}
    \item \textbf{Data.} We provide metadata for every instrument and each of its sounding layers, which specify which sample is played and how it is manipulated. We also curate three instrument subsets (General MIDI, Verified Label, and World Instrument) and official train, validation, and test splits that prevent the same audio samples from appearing in both training and evaluation data.
    \item \textbf{Instrument retrieval.} We provide audio- and text-based instrument retrieval using LAION-CLAP, allowing users to navigate the corpus.
    \item \textbf{Synthesis infrastructure.} The unified synthesis interface includes updated Python bindings for the underlying synthesis engines, together with a PyTorch dataloader fast enough to synthesise notes on the fly in common training settings (Figure~\ref{fig:dataloading}).
    \item \textbf{Dataset comparison.} We compare SIMAP with four existing datasets, three of musical instrument sounds and one of general sounds. SIMAP offers broader overall coverage across acoustic, synthetic, and general sounds than any of them.
    \item \textbf{Downstream evaluation.} We demonstrate SIMAP's effectiveness on an instrument identity learning task, where a model trained on SIMAP generalises better to unseen data than the same model trained on NSynth.
\end{itemize}

We release the SIMAP dataset on Hugging Face at \url{https://huggingface.co/datasets/tiianhk/simap}, the code for the synthesis infrastructure and experiments on GitHub at \url{https://github.com/tiianhk/simap}, and a demo page for exploring text labels and listening to audio examples at \url{https://tiianhk.github.io/simap-demo/}.

\section{Background}\label{sec:bg}

\subsection{MIDI}
MIDI (Musical Instrument Digital Interface) is a standard protocol for representing musical performance through digital events and control messages. Sample-based instruments are conventionally controlled via MIDI, and SIMAP instruments follow this convention. Note events specify pitch and velocity, with note-on and note-off messages indicating when notes begin and end. Despite its widespread use, we acknowledge that MIDI is not a neutral or universal representation of music. Its design privileges keyboard-oriented, discrete-note performance, making it less suited to instruments that rely on continuous pitch or to performance interfaces that cannot easily be mapped to a keyboard~\citep{mcpherson2026notes}. Later extensions such as MPE (MIDI Polyphonic Expression), used by dedicated controllers such as the ROLI Seaboard and the LinnStrument, allow pitch and other expressive parameters to be controlled independently for each note. However, MPE remains organised around discrete notes.

SIMAP inherits these limitations due to the use of MIDI. What SIMAP aims to provide, however, lies in an aspect that MIDI leaves largely unaddressed: timbre. MIDI messages specify which notes are played, when, and how loudly, but not how they sound. The closest MIDI comes is the General MIDI specification, which standardises a palette of 128 instruments and 47 percussion sounds. SIMAP, by contrast, provides 97,494 instruments.

\subsection{Sample-Based Synthesis}\label{sec:samplebased}

Sample-based synthesis generates sound by playing back pre-recorded audio samples. These samples need not cover every possible pitch or dynamic level, and in practice gaps are common. When a MIDI note requests a pitch or velocity not directly represented by a sample, the instrument can reuse a sample recorded under different conditions. For example, it can shift the sample's pitch by changing the playback rate. For sustained sounds, portions of a sample can be looped during playback, allowing notes of arbitrary duration. As a result, a sample based instrument can generate many sounds from a small collection of recordings.

SoundFont is a widely used format for sample-based instruments. A SoundFont 2 (SF2) file packages everything (audio samples, instrument definitions\endnote{In SoundFont terminology, an \textit{instrument} is a lower-level component from which presets are built. This is the only place in this paper where ``instrument'' carries this technical meaning. Elsewhere, we mean it in the context of a SIMAP instrument, that is, a loaded SoundFont preset or SFZ file.}, presets, and parameters controlling sample playback and processing) into a single binary file. One SF2 file can contain many presets, each a playable instrument selected by its bank and program number. For example, a General MIDI SoundFont typically contains 128 presets for the pitched instruments, plus one percussion preset that maps individual keys to 47 percussion sounds. SoundFont 3 (SF3) retains the SF2 structure but stores samples in compressed form (Ogg Vorbis) to reduce file size. SFZ~\endnote{https://sfzformat.com.} is a more recent format that offers greater flexibility in instrument design. An SFZ instrument is defined in a human-readable text file, with audio samples stored separately, which makes instruments easier to inspect and edit. Unlike a SoundFont, an SFZ file defines a single instrument. Throughout this paper, a SIMAP instrument therefore refers to either one SoundFont preset or one SFZ file.

The formats also differ in how they define sound processing. SF2 provides a fixed set of parameters, including two envelopes, two low-frequency oscillators (LFOs), a resonant low-pass filter, panning, and chorus and reverb send levels. Its processing structure and available controls are largely predefined, and the actual chorus and reverb effects are determined by the synthesiser. SFZ, by contrast, allows a more flexible processing structure. This includes envelopes defined by an arbitrary number of breakpoints rather than a fixed set of stages, multiple LFOs and filters, and additional processors such as equalisers, compressors, and distortion, which the designer can chain in arbitrary order. This gives SFZ a richer and more customisable space for sample manipulation.

For readers interested in virtual instruments and digital synthesis beyond sample-based synthesis, we refer to~\citet{smith2004virtual,smith1991viewpoints}.

\subsection{Prior Datasets}

\subsubsection{Single-Source Datasets} 

Among the earliest is the McGill University Master Samples (MUMS), released by~\citet{opolko1987mums} on three CDs and later expanded to DVDs. It contains over 6,000 samples of most classical and popular instruments, and it was widely used in timbre research, for example in the Timbre Toolbox~\citep{peeters2011timbre}. But MUMs was distributed only by physical copies and no official digital version was ever circulated, making it unavailable today.

Studio On Line (SOL) is distributed in three versions~\citep{cella2020orchideasol}. TinySOL and OrchideaSOL contain 2,913 and 13,265 notes, respectively, from 14 orchestral instruments such as the bass tuba and the french horn. TinySOL covers only the ordinary playing style, whereas OrchideaSOL also includes mutes and extended playing techniques, such as tremolo and sforzato on the violin. FullSOL is the complete collection, with 23,819 samples from 16 instruments covering 146 playing techniques in total. TinySOL and OrchideaSOL are freely available, whereas FullSOL requires a paid Premium subscription to the IRCAM Forum. SOL has long served as the sample database for target-based computer-aided orchestration, which searches for combinations of instrument samples that approximate a target sound, and OrchideaSOL is the default database of the Orchidea framework~\citep{cella2022orchidea}.

Good-Sounds~\citep{romanipicas2015real} contains single notes and scales played by 15 professional musicians on 12 instruments, including deliberately flawed examples of attributes such as pitch stability and attack clarity. It was created to train a real-time system that scores the performance quality of single notes, complementing the functionality of a tuner.

The RWC Musical Instrument Sound Database~\citep{goto2003rwc} covers 50 instruments recorded at semitone intervals, with variations in playing style, dynamics, manufacturer, and performer. It has been widely used for musical instrument identification, for example to model how an instrument's timbre varies with pitch~\citep{kitahara2003musical}. In this work, we use it as evaluation data for our trained models, and we describe it in detail in Section~\ref{sec:rwc}.

NSynth~\citep{engel2017neural} and Synth1B1~\citep{turian2021one} provide isolated notes at a much larger scale. NSynth contains 305,979 notes rendered with sample-based instruments, while Synth1B1 uses a modular synthesiser to generate an unlimited number of sounds by sampling synthesis parameters. More recently, \citet{cameron2026dataset} released Sylenth1-10KPresets, which applies a similar parametric approach to the commercial synthesiser Sylenth1. It pairs 292 factory presets with 10,000 variants sampled from distributions fitted to those presets, each rendered at a single pitch and annotated with AudioCommons timbre descriptors~\citep{pearce2017timbral}.

Other single-source datasets contain musical phrases rather than isolated notes. Medley-solos-DB~\citep{lostanlen2016deep}, for example, consists of 21,571 three-second solo excerpts of eight instruments, drawn from MedleyDB~\citep{bittner2014medleydb} for training and from solosDb~\citep{joder2009temporal} for testing, and is widely used for instrument recognition.

\begin{table*}[ht]
    \centering
    \small
    \begin{tabular}{l r l r l r l r}
        \toprule
        & & \textit{artifact-level filtering} & & \textit{file-level filtering} & & \textit{instrument-level filtering} & \\
        \midrule
        \multirow{3}{*}{Artifact number} & 8,058 & $-$1,900 (licence) & & & & & \\
        & & $-$1,320 (format) & & & & & \\
        & & $-$1,718 (accessibility) & 3,120 & \textcolor{gray}{$-$279} & \textcolor{gray}{2,841} & \textcolor{gray}{$-$30} & \textcolor{gray}{\textbf{2,811}} \\
        & & & \multicolumn{1}{c}{$\downarrow$} & & & & \\
        \multirow{2}{*}{File number} & & & 9,036 & $-$197 (duplication) & & & \\
        & & & & $-$513 (no instrument) & 8,326 & \textcolor{gray}{$-$1,239} & \textcolor{gray}{\textbf{7,087}} \\
        & & & & & \multicolumn{1}{c}{$\downarrow$} & & \\
        Instrument number & & & & & 141,152 & $-$43,658 (duplication) & \textbf{97,494} \\
        \bottomrule
    \end{tabular}
    \caption{SIMAP's 97,494 instruments (from 7,087 files in 2,811 artifacts) result from progressive filtering of musical-artifacts.com at three granularities: artifacts, the instrument files they contain, and the instruments in those files. Reasons for exclusion are in brackets; grey entries are coarser items removed by filtering at a finer level.}
    \label{tab:filtering}
\end{table*}

\subsubsection{Multitrack Datasets} 
They provide individual instrument tracks alongside their mixtures, primarily supporting source separation and transcription. Several datasets are built from real recordings. 
MedleyDB~\citep{bittner2014medleydb} contains 122 multitrack recordings (196 in version 2.0), annotated with the instrument category of each stem, the pitch of monophonic stems, and the predominant melody of each mix.
MUSDB18~\citep{rafii2017musdb18} provides 150 songs separated into four stems: vocals, drums, bass, and other. MoisesDB~\citep{pereira2023moisesdb} contains 240 songs organized into a two-level taxonomy comprising 11 top-level stems, each subdivided into finer source categories. 
URMP~\citep{li2018creating} contains 44 classical chamber pieces assembled from separately recorded instrumental parts, with frame-level pitch and note-level transcriptions for each track. 

As real multitrack recordings are costly to produce, other datasets render audio from MIDI. Slakh2100~\citep{manilow2019cutting} and EnsembleSet~\citep{sarkar2022ensembleset} use commercial sample libraries (Native Instruments Komplete and Spitfire BBC Symphony Orchestra, respectively) to produce 2,100 songs and 80 chamber pieces.
CocoChorales~\citep{wu2022chamber} is fully generated by neural networks: Coconet~\citep{huang2017counterpoint} generates eight-bar four-part chorales as MIDI, and MIDI-DDSP~\citep{wu2022mididdsp} renders them as audio, yielding 240,000 pieces.
Despite their differences, these datasets provide only track-level audio. Note-level information, when available, is provided as annotations, such as aligned MIDI or transcriptions, rather than as isolated note recordings. Extracting individual notes directly from tracks is non-trivial, as notes may overlap through their release tails and, in polyphonic instruments, may sound simultaneously.

\section{The SIMAP Dataset}\label{sec:simap}

\subsection{The Musical Artifacts Platform}\label{sec:musicalartifacts}

Musical Artifacts is a community-driven platform for sharing and preserving digital music resources, including sample-based instruments used in music production. Users can upload their own resources and discover and reuse those shared by others. Like Freesound~\citep{fonseca2017freesound}, the platform requires uploaders to specify a license for each upload. The data is accessible through an official API, which we used to download SIMAP. The platform recently updated its AI policy\endnote{https://musical-artifacts.com/ai-policy.}, which requires the platform owner's permission for the use of its data in AI training. We have obtained this permission for SIMAP, on the condition that any AI training using the data is conducted exclusively for non-commercial research purposes.

\subsection{Data Collection, Filtering, and Splitting}\label{sec:filtering}

Table~\ref{tab:filtering} summarises how SIMAP was built from musical-artifacts.com. We consider only instrument files in the SF2, SF3, and SFZ formats. A single uploaded artifact may contain several such files. In addition, as explained in Section~\ref{sec:samplebased}, a SoundFont file can contain multiple presets, each of which we treat as a SIMAP instrument. We therefore collect data as artifacts and filter it at three levels in turn: artifacts, files, and instruments.

\noindent\textbf{Artifacts.} Of the 8,058 artifacts on the site as of 24 February 2026, we exclude 1,900 whose licences do not permit redistribution (accepted licences are listed in Table~\ref{tab:licence_distribution}), 1,320 that contain no instrument file, and 1,718 whose page could not be accessed via the official API or that offer no file to download. This leaves 3,120 artifacts.

\noindent\textbf{Files.} These artifacts contain 9,036 instrument files. We remove 197 files that are byte-identical copies of another file and 513 that cannot be loaded or produce no sound, leaving 8,326 files.

\noindent\textbf{Instruments.} Loading these files yields 141,152 instruments. Of these, 43,658 duplicate an earlier instrument, sharing the same samples and the same sample manipulation, and are removed, leaving 97,494. These duplicates are not caught at the file level, because the files containing them are not identical. Such files only partially overlap, sharing some instruments but not others.

Removing items at one level can leave items at the level above empty. For example, if every instrument in a file is removed as a duplicate, the file no longer contains anything and is removed as well. Likewise, an artifact is removed if all of its files have been removed. These additional removals are shown in grey in Table~\ref{tab:filtering}. As a result, the 97,494 instruments come from 7,087 files in 2,811 artifacts.

\noindent\textbf{Data Splits.} Among the 97,494 remaining instruments, 49,528 (50.8\%) contain samples that are not shared with any other instrument in the dataset. The remaining instruments share at least one sample with another instrument. We use this distinction to construct an 8:1:1 train/validation/test split. Training instruments are drawn from the full collection, whereas validation and test instruments are selected exclusively from the group with no sample overlap with any other instrument. This ensures that no audio sample used by a validation or test instrument is shared with a training instrument. The resulting split contains 77,996 training instruments, 9,749 validation instruments, and 9,749 test instruments.

\begin{table}[ht]
    \centering
    \begin{tabular}{ll}
        \toprule
        \textbf{Path} & \textbf{Description} \\
        \midrule
        <artifact\_id>/...
            & Instrument files \\
        metadata.*
            & One row per instrument \\
        keymap.parquet
            & One row per sounding layer \\
        *\_subset.json
            & Three subsets \\
        split.json
            & Train/validation/test split \\
        sonnet5\_text\_filtering.json
            & LLM-based label cleaning \\
        gm\_*.json
            & General MIDI reference tables \\
        \bottomrule
    \end{tabular}
    \caption{Overview of SIMAP dataset files on Hugging Face.}
    \label{tab:dataset_files}
\end{table}

\subsection{Distributed Files}

\begin{figure*}[ht]
\begin{tikzpicture}
\def\w{0.32\textwidth}
\node at (0,0) {
\includegraphics[width=\w,trim=240 445 485 330,clip]{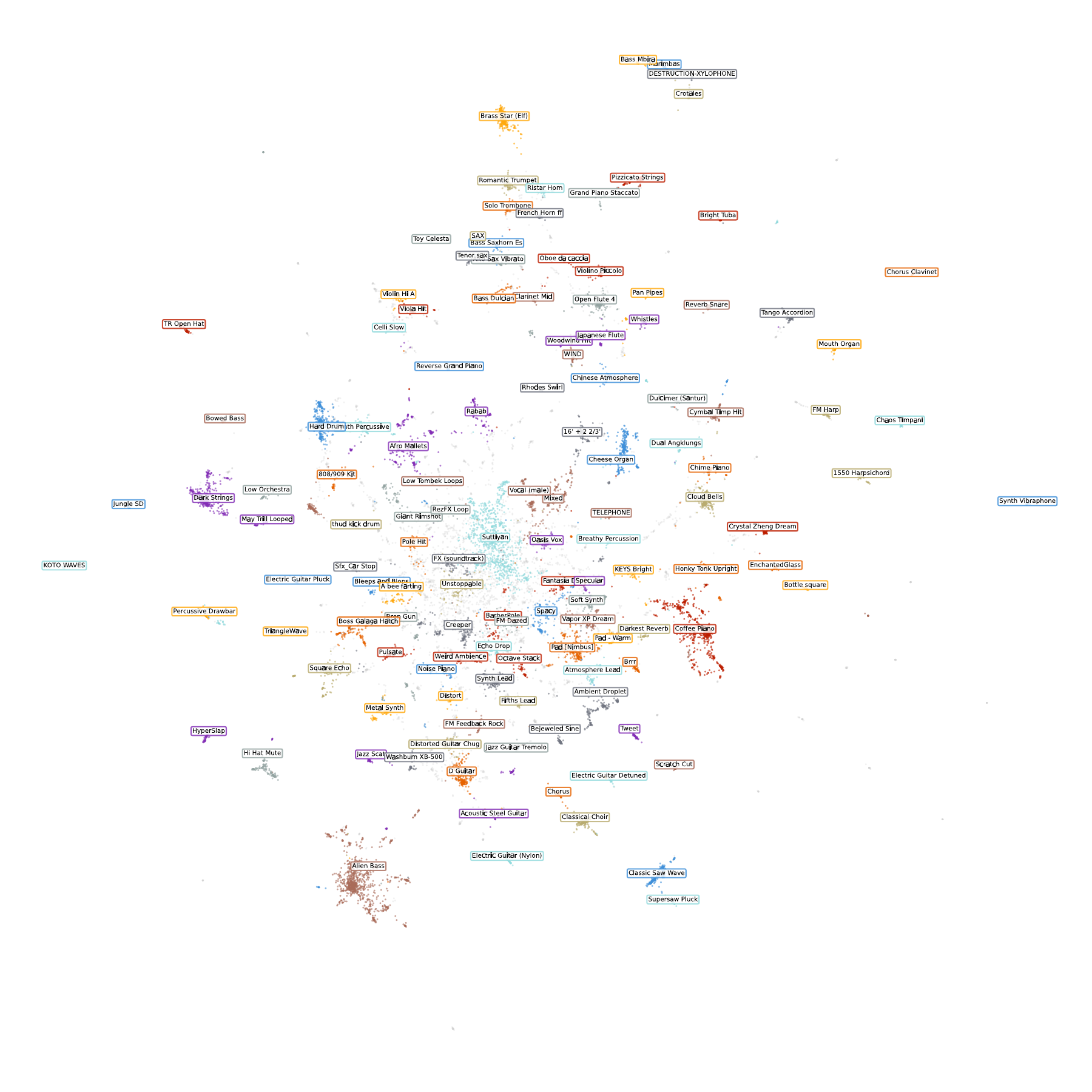}
};
\node at (0.33\textwidth,0) {
\includegraphics[width=\w,trim=373 305 352 470,clip]{figures/text_label.pdf}
};
\node at (0.66\textwidth,0) {
\includegraphics[width=\w,trim=359 640 366 135,clip]{figures/text_label.pdf}
};
\end{tikzpicture}
\caption{Zoomed-in views of SIMAP's cleaned text labels in the Qwen3-Embedding-8B space, one point per unique label. Colours mark HDBSCAN clusters (reused across clusters), grey points belong to no cluster, and each boxed name is the label nearest its cluster's centre. From left to right, the views show percussive, synthetic and acoustic instruments. An interactive version of the full space is available at \url{https://tiianhk.github.io/simap-demo/.}}
\label{fig:textlabel}
\end{figure*}

SIMAP is available on Hugging Face at \url{https://huggingface.co/datasets/tiianhk/simap}, and Table~\ref{tab:dataset_files} lists its contents. The instrument files are stored by artifact, under \texttt{<artifact\_id>/}. The metadata has one row per instrument, 97,494 in total. Each row gives the artifact's URL, author and licence, the instrument's original text label, and what is needed to locate and load it. With the synthesis infrastructure (Section~\ref{sec:synth_infra}), these fields fully determine how the instrument is loaded. \texttt{keymap.parquet} describes what sounds when each key of an instrument is played. It has one row per sounding layer, recording which sample the layer plays, identified by its hash, and how the sample is processed. These are the fields compared by the instrument-level deduplication in Section~\ref{sec:filtering}. The subset JSON file and \texttt{split.json} list instruments by their row indices in the metadata. The three subsets are described in Section~\ref{sec:subsets}, and the General MIDI subset is built against the General MIDI reference tables. Finally, \texttt{sonnet5\_text\_filtering.json} maps each original text label to its cleaned form, produced as described in Section~\ref{sec:textlabel}.

\subsection{Text Labels}\label{sec:textlabel}

Each SIMAP instrument has a text label. An SFZ file defines a single instrument, so we use its filename as the original label. A SoundFont file can contain several presets, each a SIMAP instrument. We use the parsed preset name, which is given by the instrument's author.
 
These labels can be noisy and sometimes entirely uninformative, so we clean them with an LLM (Claude Sonnet 5). The model keeps sound descriptions, removes uninformative indices and identifiers (e.g., ``Instr bnk 0'' and the ``2'' in ``Piano 2''), and expands meaningful abbreviations (e.g., ``SynBa'' to ``Synth Bass''). After cleaning, 24,990 instruments (25.6\%) have no label because the original was judged meaningless, 41,522 (42.6\%) keep their original label, and 30,982 (31.8\%) receive a rewritten one. The number of unique labels falls from 34,124 to 16,266, a reduction of 52.3\%.
 
To visualise the cleaned labels (see Figure~\ref{fig:textlabel} for local views), we embed each unique label with Qwen3-Embedding-8B~\citep{zhang2025qwen3} and reduce the embeddings with UMAP~\citep{mcinnes2018umap}, to 50 dimensions for HDBSCAN clustering~\citep{campello2015hierarchical} and to 2 dimensions for display. This gives 130 clusters, with 24.9\% of labels assigned to none. The full visualisation is available at \url{https://tiianhk.github.io/simap-demo/}.

We provide the mapping from original to cleaned labels as a separate file (Table~\ref{tab:dataset_files}), while the metadata keeps the original labels. Since the cleaning depends on the prompt and the LLM, keeping the mapping separate allows it to be updated as the procedure evolves.

\subsection{The Synthesis Infrastructure}\label{sec:synth_infra}
  
SIMAP instruments come in SoundFont (SF2/SF3) and SFZ formats, which we render with FluidSynth and sfizz, respectively. To parse and render all formats from Python, we extended PyFluidSynth with parsing features that expose each instrument's sounding layers~\citep{tianpyfluidsynth}, and developed pysfizz, Python bindings for sfizz that support both parsing and rendering~\citep{tianpysfizz}. On top of these, we provide a single synthesis interface in Python that works for all formats.

With this interface, a user loads an instrument by its row in the metadata and renders a note by specifying its pitch, velocity, note duration and render duration. Together with the instrument index and the sample rate, these inputs fully specify the rendered sound. We later show in Section~\ref{sec:speed} and Figure~\ref{fig:dataloading} that this infrastructure is fast enough for on-the-fly synthesis during model training.

\subsection{CLAP-Based Instrument Retrieval}\label{sec:inst_retrieval}

Beyond finding instruments by their text labels, we also provide CLAP-based retrieval, where the user can retrieve instruments based on audio or text queries. Text labels, even after cleaning, can be inaccurate and they do not indicate an instrument's quality. For example, an instrument labelled ``violin'' may be only a weak electronic approximation of one. With CLAP-based text retrieval, we find that the retrieved instruments are faithful to the text query and meet a certain level of quality. Retrieving with an audio query instead returns instruments that produce sounds similar to a reference recording, turning an audio sample into a playable instrument.

To enable instrument retrieval in the CLAP space, each instrument is assigned an embedding computed from its audio. We render one note for every mapped key of the instrument from A0 to C8, embed each note with CLAP, and take the average of these audio embeddings as the instrument embedding. We keep the average unnormalised, so that the dot product between a unit-length query embedding and the instrument embedding equals the average of the query's cosine similarities with the individual notes. Scoring a query against one vector per instrument is therefore equivalent to comparing it with every note and averaging the scores. We experiment with instrument embeddings using two LAION-CLAP checkpoints, a general-audio (630k-audioset-fusion-best) and a music model (music\_audioset\_epoch\_15\_esc\_90.14). The retrieval can be conducted with either or both. When both are used, the two scores are added for ranking. We recommend using both, as we find empirically that they return different but equally convincing instruments given audio or text queries.

\subsection{SIMAP Subsets}\label{sec:subsets}
The full SIMAP collection is large but heterogeneous, and its text labels range from precise to uninformative. To make SIMAP easier to use for specific purposes, we derive three curated subsets: General MIDI, Verified Label, and World Instrument. For the General MIDI and Verified Label subsets, listening informs the tuning of the automated pipeline's hyperparameters, whose chosen values are stated directly. For the World Instrument subset, every instrument is individually checked through listening. Based on these listening checks, all three subsets meet our subjective judgement of good sound quality. Audio samples rendered from instruments in each subset are available at \url{https://tiianhk.github.io/simap-demo/}.

\subsubsection{General MIDI Subset}

A SoundFont file organises its presets into \textit{banks}: within a file, each preset is addressed by a bank number and a \textit{program} number from 1 to 128, so a bank groups up to 128 presets of the same file. The GM specification standardises what these programs should be. It maps each program number to an instrument name, from program 1, an acoustic grand piano, to program 128, a gunshot. For drum kits, which play a different percussion sound on each key, it likewise maps each key number to a name, from note 35, an acoustic bass drum, to note 81, an open triangle. We provide both mappings as reference tables (Table~\ref{tab:dataset_files}) and use their standardised names as text queries in the CLAP space (Section~\ref{sec:inst_retrieval}).

Much multi-track MIDI data follows the GM specification, and Slakh2100~\citep{manilow2019cutting}, for example, renders its audio from such data. By identifying high-quality GM instruments within SIMAP, we provide multiple instrument choices for each program number, as well as multiple GM drum kits, for rendering such MIDI into audio.

To find GM banks, we score each bank by summing, over its 128 programs, the score between the instrument at that program and the GM name of the program. A high score thus requires both covering the sound set and matching each program. The question is positional: whether program 57 is a trumpet, not whether a trumpet is somewhere in the bank. We keep the banks that score at least 90\% of the best. This gives 25 banks, with 3,143 instruments across the 128 programs.

To find GM drum kits, we score each instrument key by key. For each key from 35 to 81, we compute the score between that key's audio embedding and the GM name of the note, and sum these scores over the keys. We keep the instruments that score at least 85\% of the best, giving 1,069 drum kits. In total, the subset contains 4,212 instruments.

\subsubsection{Verified Label Subset}

\begin{figure}[t]
    \centering
    \includegraphics[width=\columnwidth]{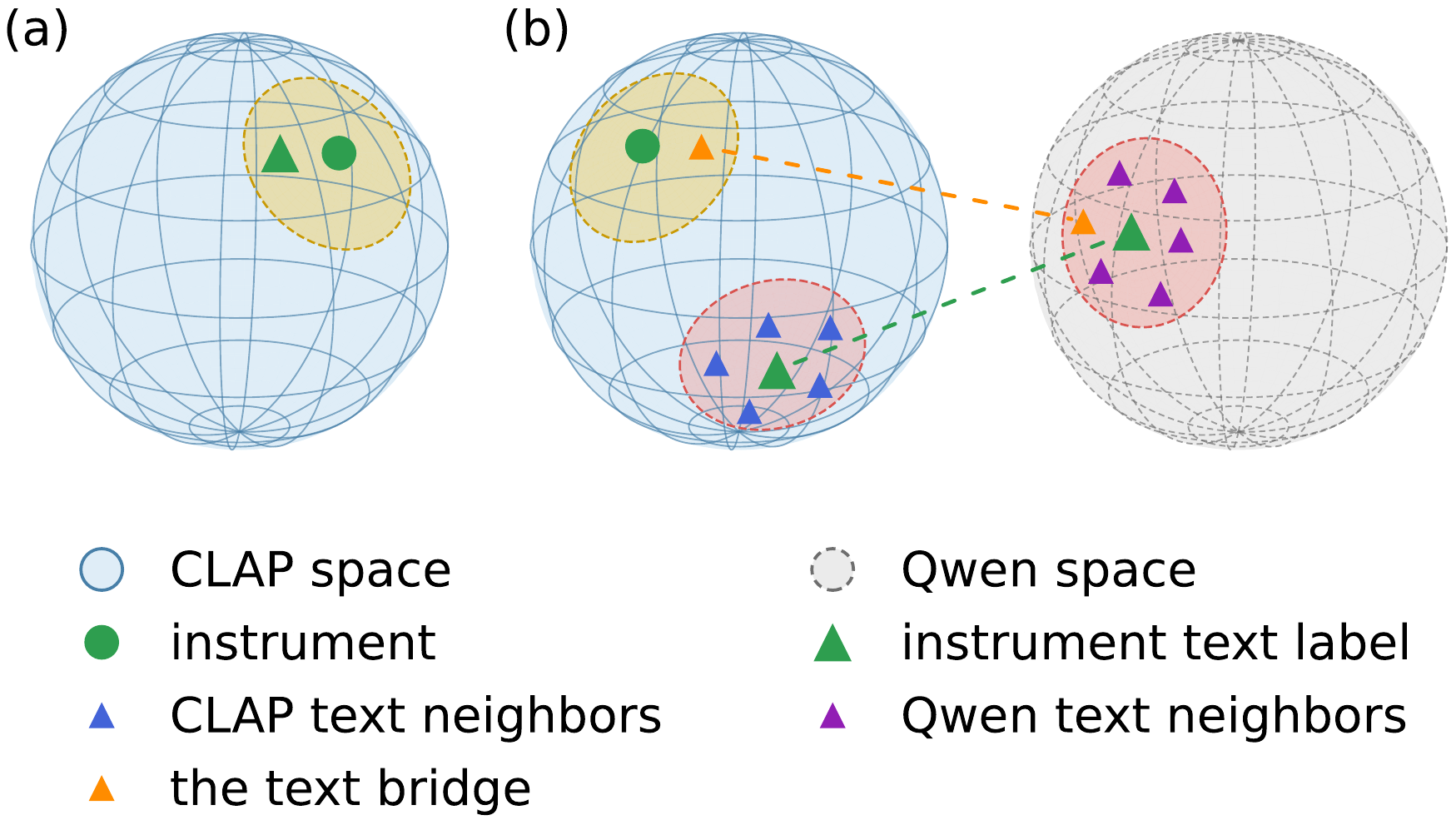}
    \caption{Construction of the verified-label subset using hyperspherical embedding spaces: LAION-CLAP's joint audio-text space and Qwen3-Embedding-8B's text space. \textbf{(a)} Direct: the instrument's label falls within the instrument's vicinity in CLAP space, confirming it from the audio. \textbf{(b)} Bridged: we consider a target label poorly captured by CLAP when its CLAP and Qwen neighbourhoods disagree. For such a target label, a bridge label close to the instrument in CLAP space and to the target label in Qwen space enables verification. Dashed lines connect the same labels across spaces.}
    \label{fig:verified_label}
\end{figure}

As text labels can be inaccurate, we create a subset in which every instrument is verified to match its label. Building on the retrieval approach of Section~\ref{sec:inst_retrieval}, we compare each instrument's embedding with the CLAP text embedding of its cleaned label, summing the dot products under the two checkpoints. An instrument is verified \textit{directly} when this score is at least 0.8, about 0.4 per checkpoint (see Figure~\ref{fig:verified_label}(a)).

We further find that CLAP is unfamiliar with some labels. For example, ``C3 6ft Grand'' names a grand piano, but CLAP does not embed it close to piano sounds. To address such failure cases, we use a more general, text-only embedding model, Qwen3-Embedding-8B, and search for a \textit{bridge} label: if any label in SIMAP is close enough to the instrument embedding in CLAP space and, at the same time, close enough to the target label in Qwen space, the label is verified. Following this, we successfully verify the target label ``C3 6ft Grand'' through the bridge label ``Grand Piano Hi''. 

Before bridging, however, we must confirm that CLAP indeed does not know a label. Otherwise, bridging could accept labels that CLAP already understands but that fail the direct test due to a poor match with the instrument. We measure how well CLAP knows a text label as the agreement between the two spaces: the overlap rate of the label's 100 nearest labels in both spaces. If the agreement is below 20\%, we consider the label unknown to CLAP and search for a bridge. A bridge is another label that scores at least 0.8 against the instrument in CLAP space, so that it would pass the direct test. It must also have a cosine similarity of at least 0.8 with the instrument's own label in Qwen space (Figure~\ref{fig:verified_label}(b)). Bridging only confirms an instrument's own label and never replaces it. For simplicity, Figure~\ref{fig:verified_label} shows a single CLAP space, whereas we use two checkpoints as suggested in Section~\ref{sec:inst_retrieval}. The resulting subset contains 6,904 instruments, 4,900 verified directly and 2,004 through a bridge.

\subsubsection{World Instrument Subset}

Taking advantage of SIMAP's extensive coverage, we identify musical instruments from diverse cultural contexts to curate this subset. By making it available to the research community, we hope to help address the Western-centric bias in music information retrieval research. As CLAP knows little about how they sound, we build it largely by hand, favouring quality over quantity. An LLM first proposes world instrument names found among the cleaned labels. We then listen to each candidate and compare it with online recordings of the real instrument, selecting for diversity. The resulting 128 instruments include, for example, the tanbur (Mesopotamia, Southern or Central Asian), surdo (Brazilian), pungi (Indian), yangqin (Chinese), bonang kenon (Indonesian), bagpipe (European), balafon (African) and didjeridu (Australian).

\subsection{Licensing and User Restrictions}\label{sec:licence}

\begin{table}[t]
    \centering
    \begin{tabular}{lrr}
        \toprule
        \textbf{Licence} & \textbf{Instruments} & \textbf{Artifacts} \\
        \midrule
        CC BY 3.0 & 39,775 & 1,353 \\
        WTFPL v2 & 30,138 & 527 \\
        Public Domain~\endnote{Rigorously speaking, a legal status rather than a licence.} & 12,973 & 539 \\
        CC BY 4.0 & 7,687 & 224 \\
        CC BY-SA 4.0 & 2,368 & 50 \\
        GPL v3 & 1,991 & 20 \\
        FAL v1.3 & 928 & 65 \\
        CC BY-NC-SA 4.0 & 731 & 5 \\
        GPL v1 & 697 & 14 \\
        CC BY-SA 3.0 & 108 & 2 \\
        GPL v2 & 80 & 4 \\
        CC BY-NC 4.0 & 15 & 6 \\
        CC BY-NC 3.0 & 3 & 2 \\
        \midrule
        \textbf{Total} & \textbf{97,494} & \textbf{2,811} \\
        \bottomrule
    \end{tabular}
    \caption{Distribution of instruments and artifacts by uploader-declared licence. CC: Creative Commons; BY: Attribution; NC: NonCommercial; SA: ShareAlike; GPL: GNU General Public Licence; FAL: Free Art Licence; WTFPL: Do What The Fuck You Want To Public Licence.}
    \label{tab:licence_distribution}
\end{table}

SIMAP only contains artifacts whose licences permit redistribution, as summarised in Table~\ref{tab:licence_distribution}. Each instrument remains subject to the requirements of its own licence. This allows us to redistribute the full SIMAP dataset on Hugging Face. In addition to these individual licences, as mentioned, we have an agreement with the Musical Artifacts Platform that imposes a dataset-level restriction (Section~\ref{sec:musicalartifacts}): the use of SIMAP for AI training is limited to non-commercial research. This restriction applies only to AI training, not to other uses of the instruments. For example, a user may retrieve an instrument from SIMAP for music production, or use SIMAP instruments to render stimuli for listening studies. In such cases, only the instrument's individual licence applies. Under these licences, 99.23\% of instruments permit commercial use. The remaining 0.77\% are under non-commercial licences (CC BY-NC 3.0, CC BY-NC 4.0, or CC BY-NC-SA 4.0).

One concern is that licences are declared by uploaders and may be incorrect, for example, when a commercial SoundFont is released under a permissive licence. We identify such cases through the Musical Artifact community's joint efforts. For example, users have recently reported incorrect licences through GitHub issues.~\endnote{https://github.com/lfzawacki/musical-artifacts/issues/91} Once we become aware of such a case, we will update the licence or remove the instrument from Hugging Face if it is no longer legally distributable.

\section{Comparison to other datasets}\label{sec:comparison}

To better understand how SIMAP relates to other datasets, we follow~\cite{turian2021one} and compare audio samples from different datasets in the same embedding space. We include the following established datasets in this comparison: RWC Instrument Database~\citep{goto2003rwc}, NSynth~\citep{engel2017neural}, Synth1B1~\citep{turian2021one}, and FSD50K~\citep{fonseca2021fsd50k}. Among them, RWC contains real recordings of musical notes played on acoustic instruments, NSynth consists of pitched notes synthesised from commercial sample-based libraries, Synth1B1 renders sounds using random parameters on a modular synthesiser, and FSD50K is a general-purpose audio dataset that covers beyond musical sounds, comprising Freesound clips that are uniformly distributed across the AudioSet ontology~\citep{gemmeke2017audio}. Here, FSD50K serves as a reference for general sounds, as in \citet{turian2021one}. Each of these data sources is large enough for us to sample (or render) 20,000 four-second audio clips. We retain the original four-second duration of NSynth and Synth1B1 samples, render SIMAP samples to match this duration, and standardise the duration of RWC and FSD50K samples by padding shorter clips and trimming longer ones.

\subsection{Coverage and Density}

\begin{figure*}[ht]
    \centering
    \includegraphics[width=\textwidth]{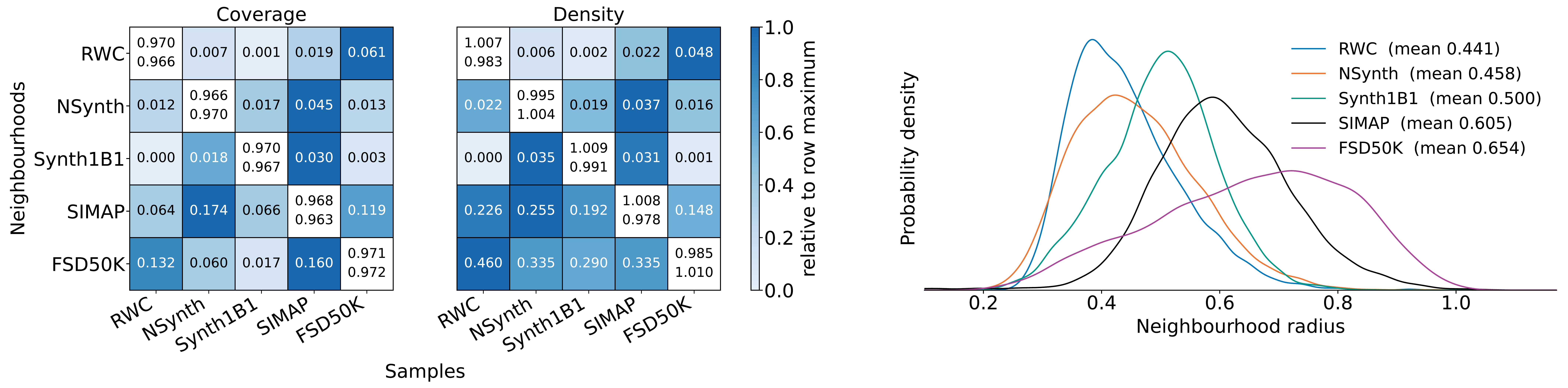}
    \caption{Datasets compared in LAION-CLAP embedding space, with $k = 5$ and 10,000 samples per dataset. \textbf{Left:} coverage and density, with each row giving the reference dataset and each column the compared dataset. Coverage measures how well the column dataset covers the reference's neighbourhoods, and density measures how much the column dataset's samples concentrate where the reference is dense. Diagonal cells compare two halves of the same dataset in both directions and are excluded from the colouring. Colour is normalised per row, relative to the row's largest off-diagonal value; numbers are unnormalised. \textbf{Right:} distribution of each dataset's $k$-nearest-neighbour radii, a measure of how widely its samples are spread in the embedding space.}
    \label{fig:prdc}
\end{figure*}

While Synth1B1 compares audio datasets in the embedding space of OpenL3~\citep{cramer2019look}, we follow recent developments in the field to use LAION-CLAP~\citep{wu2023large}. Also, rather than using maximum mean discrepancy (MMD)~\citep{gretton2012kernel}, we adopt the coverage and density metrics proposed by~\cite{naeem2020reliable}. Whereas MMD summarises the difference between two distributions in a single symmetric distance, coverage and density provide complementary, directional measures: coverage indicates how well one dataset covers the other, while density measures how much its samples concentrate where the other dataset is dense.

We use the 630k-audioset-fusion LAION-CLAP checkpoint, which yields unit-length 512-dimensional vectors, so Euclidean distance ranks pairs in the same order as cosine similarity. Each dataset's 20,000 embeddings are split at random into two disjoint halves of 10,000. Comparisons between two different datasets use their first halves, while each dataset's second half is held out for a self-comparison that serves as the baseline. We follow the setting recommended by \cite{naeem2020reliable}: 10,000 samples per set and $k = 5$ nearest neighbours.

Let $X_i$ and $X_j$ denote the sets of embedded samples from datasets $i$ and $j$. Both metrics are built on local neighbourhoods around the samples of one dataset, which we call the reference. For each $x \in X_i$, the neighbourhood $B(x, r_k(x))$ is a hypersphere centred at $x$ whose radius $r_k(x)$ is the distance from $x$ to its $k$-th nearest neighbour in $X_i$. Neighbourhoods are therefore small where the reference samples are packed closely and large where they are sparse, so together they give a local picture of where the reference data lies.

\textbf{Coverage} asks how much of dataset $i$ is reached by dataset $j$. It is the fraction of samples in $X_i$ whose neighbourhood contains at least one sample from $X_j$:
$$
\operatorname{Coverage}(X_i, X_j)
= \frac{|\{\, x \in X_i : X_j \cap B(x, r_k(x)) \neq \emptyset \,\}|}
{|X_i|}.
$$
Coverage lies between 0 and 1. A high value means dataset $j$ has samples near most of dataset $i$; a low value means some regions of dataset $i$ have no samples from dataset $j$ nearby.

\textbf{Density} asks how strongly the samples of dataset $j$ concentrate where dataset $i$ is dense. For each neighbourhood of $X_i$, we count the samples of $X_j$ that fall inside it, sum these counts over all neighbourhoods, and
normalise by $k\,|X_j|$:
$$
\operatorname{Density}(X_i, X_j)
= \frac{1}{k\,|X_j|} \sum_{x \in X_i} |\, X_j \cap B(x, r_k(x)) \,|.
$$
A sample of $X_j$ that lies in several overlapping neighbourhoods is counted once for each. Because neighbourhoods overlap most where the reference samples are packed closely, density rewards samples of $j$ that lie in dense regions of
$i$ more than those near its isolated samples. Unlike coverage, density is not bounded by 1: its expected value is 1 when both sets come from the same distribution, values above 1 indicate that dataset $j$ concentrates in the densest regions of dataset $i$, and values below 1 indicate that its samples fall in sparser regions or outside dataset $i$ altogether.

We compute both metrics for every ordered pair of datasets, giving one coverage matrix and one density matrix. In both, entry $(i, j)$ uses dataset $i$ as the reference, which builds the neighbourhoods, and dataset $j$ as the compared set, whose samples are counted. The matrices are therefore not symmetric. The diagonal entries compare the first half of each dataset with its held-out second half, showing the values expected when two sets share the same distribution. Together, coverage shows whether one dataset reaches the regions of another, and density shows how its samples are spread across them.

\subsection{Results}

Figure~\ref{fig:prdc} shows the coverage and density matrices and the distribution of neighbourhood radii for each dataset.

The diagonal entries confirm that the metrics behave as expected for same-distribution comparison: coverage ranges from 0.963 to 0.972, close to the expected value of approximately 0.969 for $k = 5$ and 10,000 samples per set, and density ranges from 0.978 to 1.010, close to its expected value of 1~\citep{naeem2020reliable}.

In comparison, all off-diagonal values are far below this baseline, showing that the datasets are clearly separated in the embedding space: each captures a largely distinct part of the audio distribution rather than duplicating another. The highest coverage between two different datasets is 0.174, so no dataset reaches more than about a fifth of another's neighbourhoods. Because neighbourhood sizes differ between datasets (Section~\ref{sec:prdc-radii}), we compare values only within a row, where all compared sets are tested against the same neighbourhoods. As a sanity check, we recompute the off-diagonal entries on the second half of each dataset's samples, which shares no samples with the first. Coverage gives the same ordering within every row, and density preserves the ordering wherever values are clearly separated, while compared sets with close values ($<0.004$) can swap places. The values in Figure~\ref{fig:prdc} and the following analysis are based on the first halves.

\subsubsection{Coverage}

Taking SIMAP as the compared set, SIMAP covers sample-based pitched notes (NSynth, 0.045), randomly parameterised synthesiser sounds (Synth1B1, 0.030), and general-purpose audio (FSD50K, 0.160) more extensively than any other dataset does. For acoustic instrument recordings (RWC), SIMAP ranks second (0.019), behind FSD50K (0.061), which also consists of real recordings, but well ahead of the other synthetic datasets (NSynth's 0.007 and Synth1B1's 0.001). Among the synthetic datasets, SIMAP thus exhibits the greatest coverage of real instrument sounds (RWC). Conversely, when considering coverage of SIMAP itself, NSynth covers the largest share of its neighbourhoods (0.174), likely because both datasets are rendered using sample-based instruments.

\subsubsection{Density}

Density complements coverage: while coverage measures how much of the reference is reached, density indicates where the compared samples land. A dataset that ranks higher in coverage than in density spreads its samples across many neighbourhoods, whereas one that ranks higher in density than in coverage concentrates them in a few dense regions.

Taking SIMAP as the compared set, density confirms the coverage results in two rows: SIMAP has the highest density for NSynth (0.037) and the second highest for RWC (0.022), again ahead of the other synthetic datasets. Where the two metrics disagree, SIMAP reaches the reference more broadly, while another dataset concentrates in a dense part of it.  This is the case for Synth1B1 and FSD50K, where SIMAP has the highest coverage but ranks second in density (tied with NSynth for FSD50K), consistent with its wide dispersion in the embedding space.

When SIMAP is used as the reference, NSynth again ranks first (0.255), but RWC, which has the lowest coverage of SIMAP (0.064), has the second-highest density (0.226). RWC samples therefore fall in a small number of densely populated SIMAP regions, suggesting that SIMAP contains a concentrated set of sounds close to real instrument recordings. FSD50K shows the opposite pattern, reaching many SIMAP neighbourhoods (0.119) but with the lowest density (0.148), as expected for a general-purpose dataset that touches many regions thinly.

\subsubsection{Distribution of the Neighbourhood Radii}\label{sec:prdc-radii}

Since every dataset is represented by the same number of samples, the distribution of the per-sample $k$-nearest-neighbour radius $r_k(x)$ provides an indication of how widely each dataset is spread in the embedding space: larger radius means that samples are more dispersed rather than packed closely together. Mean radii are smallest for RWC (0.441) and NSynth (0.458), followed by Synth1B1 (0.500), SIMAP (0.605), and FSD50K (0.654). As a general-purpose dataset spanning the AudioSet ontology, FSD50K is expected to exhibit the greatest diversity, serving as a broad-diversity reference. Among the musical sound datasets, SIMAP exhibits clear larger radii than RWC, NSynth, and Synth1B1, suggesting broader coverage of the embedding space despite its restriction to musical sounds.

The radii also explain why the matrices on the left should be interpreted row by row. Larger neighbourhoods are easier for any compared set to reach, so references with widely dispersed samples tend to receive higher coverage and density from all compared sets. This is visible in Figure~\ref{fig:prdc}: the SIMAP and FSD50K rows contain larger values than the other rows. A higher value in these rows therefore does not imply that the compared set resembles the reference more closely. For example, Synth1B1 covers SIMAP's neighbourhoods (0.066) more than SIMAP covers Synth1B1's (0.030), yet within rows the opposite holds: SIMAP is the best-covering compared set in the Synth1B1 row, whereas Synth1B1 is among the weakest in the SIMAP row. The difference in raw values reflects the larger neighbourhoods of SIMAP rather than a closer match, so we compare values only within rows.

\section{Instrument Identity Learning}

We demonstrate SIMAP's utility for model training through an instrument identity learning task, comparing models trained on SIMAP and NSynth using evaluation data from the RWC dataset, which is entirely unseen during training.

\subsection{Task} 
We study instrument identity learning. The goal is an audio embedding in which notes played by the same instrument lie close together, regardless of their pitch, loudness or duration, while notes of different instruments lie apart. Such an embedding supports audio-to-instrument retrieval. Given a recorded note, it can find the instrument in a collection that most likely produced it, or other notes played by that instrument. We train it self-supervised with the contrastive InfoNCE objective~\citep{oord2018representation, chen2020simple}: two notes of the same instrument form a positive pair, and the notes of the other instruments in the batch serve as negatives. No labels are needed beyond knowing which notes share an instrument. This makes the task a natural fit for SIMAP: its basic unit is the individual instrument, which can render an unlimited number of samples with random MIDI parameters.

\subsection{On-the-fly Data Synthesis}\label{sec:speed}
\begin{figure}[t]
    \centering
    \includegraphics[width=\columnwidth]{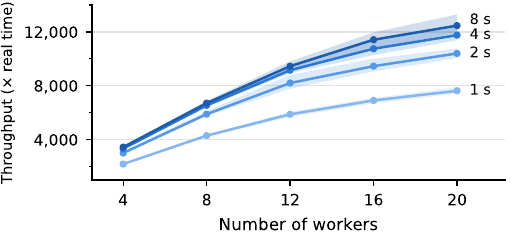}
    \caption{SIMAP data generation throughput (× real time) versus the number of data loading workers for rendering audio clips of 1–8 s (mean of 5 runs; shaded: min–max).}
    \label{fig:dataloading}
\end{figure}

We benchmark dataloader throughput under different configurations, varying the number of workers and the duration of individual audio clips. These measurements serve as a practical reference for users to assess whether on-the-fly synthesis suits their training setup.

For efficient synthesis, all instruments can be loaded into memory before training starts, so that every synthesiser is ready to render without requiring additional disk reads. We measured the memory this requires on two different machines: the training split takes 115\,GB and 98\,GB, and the whole corpus 132\,GB and 121\,GB, respectively. Because the amount is machine-specific, SIMAP measures the memory each instrument file takes the first time the dataset is used. This adapts the measurement to the user's machine and the result is cached. When memory is limited, SIMAP uses these measurements to load the corpus in chunks that fit a given budget.

For the benchmark, we load a random 16\,GB chunk of training instruments and exclude the loading time. We test 4, 8, 12, 16 and 20 dataloader workers, each with clip durations of 1, 2, 4 and 8\,s at 16\,kHz. We time each configuration for one minute, in batches of 64, after 40 warm-up batches. Each configuration is repeated five times on different instrument chunks. The results, measured on a 24-core AMD EPYC 7443P, are shown in Figure~\ref{fig:dataloading}. To give a sense of scale, with 4\,s clips and 12 workers, our pipeline generates on average 2{,}289 samples per second. This is roughly close to the rate at which NVIDIA's reference ResNet-50 implementation consumes ImageNet images during training on a single A100 GPU with mixed precision: it takes 2{,}470 images per second~\citep{nvidia_resnet50_pyt}.

\subsection{Training Data and Configurations}
NSynth~\citep{engel2017neural} also fits this task: its training split comprises 289,205 notes from 953 instruments, each recorded at up to 88 pitches and five velocities, and a positive pair is two notes of one instrument. From SIMAP we use the training split of 77,996 instruments and render each positive pair on the fly, drawing two notes with random keys, velocities and durations. We study two choices in how these notes are drawn. The first is note duration. Every NSynth note is held for 3~s, whereas on-the-fly rendering can vary the duration freely; we compare a fixed 3~s, matching NSynth as a control, with a random duration between 0.25 and 4~s, which adds a source of diversity NSynth lacks. Regardless of the sampled note duration (how long a key is held), each audio clip is rendered to a fixed 4~s. The second is a quality control on keys: a large pitch shift of the underlying samples introduces audible artefacts and lowers the quality of the rendered note. Keys are therefore either drawn from all mapped keys of an instrument (keys with at least one underlying sample), or restricted to near-native keys, whose underlying samples are pitch-shifted by at most 3 semitones, and drawn uniformly over all such keys in the corpus. Together, these two binary choices yield four SIMAP training data configurations.

All SIMAP configurations and NSynth are trained under identical conditions. Specifically, we use HTS-AT-tiny~\citep{chen2022hts}, initialised randomly, and train on 4~s audio clips sampled at 16~kHz. Following~\cite{chen2020simple}, the contrastive loss is computed on a projection of the backbone embedding, which is used for retrieval. All models are trained using AdamW with a constant learning rate of $10^{-4}$, 64 positive pairs per batch, and 400k training steps. We evaluate each model at the final training step, by which point the evaluation scores have plateaued for all models.

\subsection{Evaluation}\label{sec:rwc}

\begin{table*}[t]
    \centering
    \small
    \setlength{\tabcolsep}{3pt}
    \begin{tabular}{lll cccccccc}
    \toprule 
      \multirow{2}{*}{Training data} & \multirow{2}{*}{Note duration} & \multirow{2}{*}{Keys} & All & Vocals & Guitars & Strings & Woodwinds & Keys & Brass & Percussion \\
      & & & 294 / 89.2k & 18 / 19.4k & 28 / 19.2k & 15 / 14.9k & 36 / 12.5k & 24 / 12.3k & 12 / 8.0k & 161 / 2.9k \\
      \midrule
      None & -- & -- & .044 & .034 & .074 & .042 & .024 & .033 & .022 & .100 \\
      \midrule 
      NSynth & fixed  & -- & .154 & .102 & .251 & .104 & .121 & .187 & .124 & .192 \\
      SIMAP & fixed  & all & .178 & .151 & .280 & .094 & .139 & .238 & .115 & .201 \\
      SIMAP & random & all & .184 & \textbf{.155} & .278 & .106 & .151 & .250 & .121 & .197 \\
      SIMAP & fixed  & near-native & .187 & .144 & .284 & .113 & .155 & .256 & .130 & .209 \\
      SIMAP & random & near-native & \textbf{.205} & .153 & \textbf{.293} & \textbf{.132}
             & \textbf{.180} & \textbf{.307} & \textbf{.140} & \textbf{.213} \\
      \bottomrule
    \end{tabular}
    \caption{Same-instrument retrieval results on RWC (mAP), overall and by instrument family. Below each family name are its numbers of instruments and queries. Each query is ranked against all other RWC clips. None training data means the model is evaluated with its randomly initialised weights. Notes are held for a fixed 3~s or a random 0.25--4~s. Near-native keys are those whose underlying samples are pitch-shifted by at most 3 semitones, and they are sampled uniformly during training. Best per column in bold.}
    \label{tab:rwc}
\end{table*}

We evaluate on the RWC Musical Instrument Sound Database~\citep{goto2003rwc}, real recordings that none of the models sees during training. Synth1B1 and FSD50K are unsuitable for this evaluation because they do not organise sounds by individual instruments. Other datasets, such as OrchideaSOL, Good-Sounds, and Medley-solos-DB only contain a small number of instruments (8-14), therefore can not provide reliable and informative evaluation compared with RWC.

RWC catalogues 50 instruments: 44 pitched instrument types, each typically recorded on three individual instruments by different musicians, and six percussion sets, each containing many individual drums and cymbals. We treat every individual instrument as an independent identity, giving 294 instruments: 133 pitched and 161 percussive. RWC groups the pitched instruments into six categories (vocals, guitars, strings, woodwinds, keys and brass) and the percussion into sixteen categories, which we merge into a seventh, giving seven families in total. Within a family, instruments can be very similar: RWC's three pianos, a Yamaha, a B\"osendorfer and a Steinway, each played by a different musician, are counted as three independent instruments. Within a single instrument, the recordings can vary in pitch (up to 7 octaves), loudness (forte, mezzo, piano), articulation (piano normal vs.\ repeated-note tremolo), mutes (trumpet open vs.\ cup mute), mallets (vibraphone hard vs.\ soft mallets), bowing position (violin sul ponticello vs.\ sul tasto), vowel (a soprano singing ``a'' vs.\ ``u'') or strike point (ride cymbal cup vs.\ edge). Since individual notes can vary in duration, we reuse the processing in Section~\ref{sec:comparison} to normalise their duration to 4 seconds, matching the model input length during training.

NSynth's instrument families cover all of RWC's families except percussion. Within an instrument, however, its notes vary only in pitch and loudness, and SIMAP's renders vary in little more, adding note duration. Neither contains the variation in playing technique that RWC records, so RWC tests how far a model generalises beyond the variation it was trained on.

We measure same-instrument retrieval: each clip is used as a query against all other clips, its positives are the other clips of the same instrument, and we report mean average precision (mAP) over all queries. As a reference, we also evaluate the network with randomly initialised weights.

\subsection{Results}

Table~\ref{tab:rwc} shows that every SIMAP run outperforms NSynth. This is expected, considering that the SIMAP training split contains almost two orders of magnitude more instruments than that of NSynth (77,996 vs. 953). However, RWC covers only a small part of SIMAP's distribution (coverage of 0.064), which reduces the effect of SIMAP's larger number of instruments. Even the configuration closest to NSynth, with fixed 3~s notes and all keys, scores higher (.178 vs.\ .154 mAP). Both data generation choices improve further: random note durations over fixed ones, and near-native keys over all keys, and combining the two gives the best result (.205). The best SIMAP model also improves over NSynth in every instrument family, indicating that SIMAP's advantage is broad rather than limited to particular kinds of instruments. Strings and brass are the hardest families for all models, possibly due to their wide range of playing techniques, such as mutes, bowing positions and pizzicato. Percussion scores relatively high even without training (.100), as most of its instruments have only a few clips, largely the same stroke at different dynamics, which makes it an easier task under same-instrument retrieval.

\section{Conclusion}

We contribute SIMAP, a dataset of 97,494 sample-based instruments, along with supporting resources such as metadata, synthesis infrastructure, and curated subsets. To characterize the audio content of SIMAP, we compare its rendered samples with those from other established datasets in the embedding space, finding that SIMAP offers broader overall coverage across acoustic, synthetic, and general sounds compared to the others. We further demonstrate the potential of SIMAP for generating training data through an instrument identity learning task, in which a model trained on SIMAP generalises better to unseen real recordings than a model trained on NSynth.

Users can explore the corpus using accompanying text labels or CLAP-based retrieval with text or audio queries. We hope that SIMAP will become a versatile resource, allowing users to render instrument sounds according to their own needs for applications ranging from music production, audio machine learning and generative tasks to music perception and cognition research.

SIMAP instruments could be leveraged in future work to generate mixture data for multi-instrument transcription and source separation. We see an opportunity to connect transcription and separation through resynthesis: if a system can infer which instruments are playing which notes in a mixture, it could use the corresponding SIMAP instruments to render each part individually, thus turning transcription predictions into separated audio sources.

Finally, we acknowledge the following limitations of SIMAP. First, it inherits the limitations of MIDI: instruments are played as discrete notes through an essentially keyboard-like interface, requiring pitch, velocity, and duration. Second, the audio and text-label quality of each instrument is not reliably assessed. To the best of our knowledge, no model currently achieves assessment quality comparable to that of a human annotator. We therefore use CLAP-based retrieval and rely on listening to tune the hyperparameters, which only allows us to curate small subsets of instruments. Third, licences are declared by uploaders and may be unreliable. We will continue to monitor feedback from the Musical Artifacts community, welcome reports of incorrect licences, and keep our Hugging Face repository up to date accordingly.


\nolinenumbers
\theendnotes

\begin{acknowledgements}[Acknowledgements]
The authors would like to thank Ben Hayes for valuable discussion. This research utilised Queen Mary’s Apocrita HPC facility, supported by QMUL Research-IT. http://doi.org/10.5281/zenodo.438045.
\end{acknowledgements}

\begin{fundinginfo}[Funding information]
This work is supported by the EPSRC UKRI Centre for Doctoral Training in Artificial Intelligence and Music (grant number EP/S022694/1).
\end{fundinginfo}



\begin{authoraff}[AUTHOR AFFILIATIONS]
\end{authoraff}
\clearpage

\bibliographystyle{apaTISMIR}
\bibliography{references}
\label{endPage_Label}

\end{document}